\documentclass[10pt,a4paper,twocolumn]{article}

\usepackage[utf8]{inputenc}
\usepackage[T1]{fontenc}
\usepackage{lmodern}
\usepackage{amsmath,amssymb,amsthm}
\usepackage{stmaryrd}
\usepackage{graphicx}
\usepackage{booktabs}
\usepackage{microtype}
\usepackage[margin=1.8cm]{geometry}
\usepackage{xurl}
\usepackage[hidelinks]{hyperref}
\usepackage{cite}
\usepackage{caption}

\let\oldunderscore\_
\renewcommand{\_}{\oldunderscore\allowbreak}

\newtheorem{theorem}{Theorem}
\newtheorem{lemma}{Lemma}
\newtheorem{proposition}{Proposition}

\title{\textbf{Error Detection versus Zero-Noise Extrapolation for Logical $\mathrm{CCZ}$ Magic in the $\llbracket 8,3,2 \rrbracket$ Code on Heavy-Hex and Trapped-Ion Processors}}

\author{
  Filipe Martins Vono\thanks{Corresponding author. Centro Universit\'ario de Belo Horizonte (UniBH), Belo Horizonte, MG, Brazil. ORCID: \href{https://orcid.org/0009-0009-4994-8533}{0009-0009-4994-8533}. Email: \texttt{contatofilipevono@gmail.com}},
  \quad Val\'eria Gonzaga Santos\thanks{Independent researcher, Belo Horizonte, MG, Brazil. Email: \texttt{gonzagasantosva@gmail.com}},
  \quad Andr\'e Oliveira Naufel de Toledo\thanks{Centro Universit\'ario de Belo Horizonte (UniBH) / \^Anima Educa\c{c}\~ao, Belo Horizonte, MG, Brazil. Email: \texttt{andre.toledo@animaeducacao.com.br}}
}

\date{December 2026}

\begin{document}
\maketitle

\begin{abstract}
We establish when single-block Pauli readouts and two-copy Bell measurements certify logical non-stabilizerness (magic) of a transversal controlled-controlled-$Z$ ($\mathrm{CCZ}$) gate in the $\llbracket 8,3,2 \rrbracket$ color code, and benchmark $\llbracket 8,3,2 \rrbracket$ error detection against gate-folded zero-noise extrapolation (ZNE) across twelve hardware jobs on two IBM Heron~r2 processors (\texttt{ibm\_fez}, \texttt{ibm\_kingston}) and an all-to-all trapped-ion processor (\texttt{IonQ Forte Enterprise}). Our primary certification operates without post-selection, under common preparation and trusted Pauli readout: extending linear-programming and nonlinear bounds across all $32$ syndrome sectors of the eight-qubit decoder, we prove that the $5/6 = 83.33\%$ win-rate ceiling holds in every sector. In a frozen-preparation interleaved superconducting campaign ($4{,}096$ shots/context), raw eight-qubit readout ($100\%$ acceptance) certifies magic at $87.92 \pm 0.58\%$ and $87.66 \pm 0.58\%$ ($32$-sector held-out margins $+0.422 \pm 0.057$, $+0.532 \pm 0.080$; $95\%$ CIs), while explicit-rejection face-check witnesses ($36$ observables) preserve positive margins ($+0.452 \pm 0.076$, $+0.515 \pm 0.075$). Second, Bell syndrome-equality filtering can couple independent physical stabilizer blocks---yielding $\mathcal{W}_2 = 1.5406\,$bits at $12.5\%$ acceptance and $0.6781\,$bits at $41.2\%$ acceptance---whereas any \emph{post-selected} logical product $\rho_L\otimes\sigma_L$ of stabilizer mixtures obeys $\mathcal{W}_2 < 0.4422\,$bits. Treating 16-qubit post-selected Bell sampling as a diagnostic under logical factorization, heavy-hex $\llbracket 8,3,2 \rrbracket$ reaches $\mathcal{W}_2 = 1.534 \pm 0.056$ and $1.474 \pm 0.057\,$bits ($41.2\%$--$41.5\%$ acceptance), improving absolute accuracy over $\lambda=3$ ZNE on \texttt{ibm\_fez} (direct $+0.114\,$bits; 95\% CI $[+0.026,+0.172]\,$bits; closing at $\lambda_{\mathrm{eff}}\approx 1.88$), while all-to-all \texttt{IonQ Forte Enterprise} ($32\;\mathrm{CNOT}$s) attains $63.3\%$ acceptance, swap expectation $0.979 \pm 0.029$, and jackknife $\mathcal{W}_2 = 1.678 \pm 0.291\,$bits.
\end{abstract}


\section{Introduction}

Non-Clifford operations are the primary resource bottleneck in early fault-tolerant quantum computing~\cite{bravyi2005universal,leone2022stabilizer}. Encoded non-Clifford gates and magic states have recently been demonstrated across multiple platforms: Bluvstein \emph{et al.}~\cite{bluvstein2024logical} executed transversal logical $\mathrm{CCZ}$ gates in the three-dimensional $\llbracket 8,3,2 \rrbracket$ color code on reconfigurable neutral-atom arrays and measured additive two-copy logical Bell magic between encoded blocks; Honciuc Menendez, Ray, and Vasmer~\cite{honciuc2024implementing} implemented the $\llbracket 8,3,2 \rrbracket$ transversal $\mathrm{CCZ}$ on trapped-ion and IBM superconducting hardware; Wang \emph{et al.}~\cite{wang2024fault} demonstrated fault-tolerant addition in $\llbracket 8,3,2 \rrbracket$ on trapped ions; Gupta \emph{et al.}~\cite{gupta2024encoding} prepared an encoded magic state beyond break-even on IBM heavy-hex hardware; Daguerre \emph{et al.}~\cite{daguerre2025codeswitching} certified logical magic states from code switching via two-copy Bell measurements; and superconducting magic state cultivation~\cite{gidney2024cultivation,rosenfeld2026cultivation} and color-code magic-state synthesis on IBM hardware~\cite{garner2026colorcode} have further advanced encoded magic resources. In parallel, large-scale contextuality benchmarks~\cite{kumar2026contextuality} and physical-qubit non-Clifford hypergraph benchmarks~\cite{vono2026hardware} have probed non-classicality on superconducting and trapped-ion processors.

On fixed-connectivity heavy-hex hardware, routing a non-planar 3D color code such as $\llbracket 8,3,2 \rrbracket$~\cite{campbell2016smallest,kubica2015unfolding,vasmer2019three} incurs substantial $\mathrm{SWAP}$ overhead. Conversely, quantum error mitigation (QEM) methods such as zero-noise extrapolation (ZNE)~\cite{temme2017error,li2017efficient} and Clifford data regression (CDR)~\cite{czarnik2021error} avoid qubit overhead but rely on noise-scaling assumptions that can introduce systematic bias. This motivates a focused head-to-head question: \emph{for estimating the logical magic of a $\mathrm{CCZ}$ gate on heavy-hex hardware using the same two-copy Bell diagnostic, how does $\llbracket 8,3,2 \rrbracket$ error detection compare in accuracy, variance, and Clifford-control bias against physical execution and gate-folded ZNE?}

Our contributions are:
\begin{enumerate}
    \item \textbf{Exact Bell-histogram counterexamples, post-selected logical H\"older bound, and 32-sector single-block theorem (Proposition~\ref{prop:counterexample}, Lemma~\ref{lem:w2bound}, and Theorem~\ref{thm:lp}).} We construct an explicit separable mixture of eight stabilizer graph-state pairs that reproduces all $64$ Bell outcomes of $\lvert G_{\mathrm{CCZ}}\rangle^{\otimes 2}$ ($\mathcal{W}_2 = \log_2(32/11)$, $\gamma=1$), proving that Bell-magic certification requires copy factorization, and further show that Bell-basis syndrome-equality filtering can couple initially factorized physical stabilizer blocks (yielding $\mathcal{W}_2 = 1.5406\,$bits at $12.5\%$ acceptance and $\log_2(8/5) = 0.6781\,$bits at $41.2\%$ acceptance). For any post-selected factorized logical product $\rho_L\otimes\sigma_L$ of (possibly distinct) stabilizer mixtures, Cauchy--Schwarz and H\"older's inequality yield the analytic bound $\mathcal{W}_2(\rho_L\otimes\sigma_L) \le \log_2 f(s^*) < 0.4422\,$bits ($\log_2(1.35)\approx 0.4330$ achieved). For single-block readout without post-selection, we prove that the $5/6$ win-rate ceiling and LP thresholds hold across all $32$ syndrome sectors of the $8$-qubit physical decoder, and extend the LP to $36$-observable explicit-rejection witnesses when face-check filtering is applied.
    \item \textbf{Single-fault audit of $Z$-hook flag verification.} Exhaustive single-fault injection ($256$--$608$ Pauli fault events) on the $8$-, $9$-, and $16$-qubit $\llbracket 8,3,2 \rrbracket$ circuits quantifies both the elimination of malignant $Z$-only faults and the remaining $X/Y$ pathways.
    \item \textbf{Cross-platform hardware benchmark (12 jobs across 3 QPUs).} We combine equal-shot-budget simulation (raw physical, ZNE, non-circular near-Clifford CDR, and $\llbracket 8,3,2 \rrbracket$) with three superconducting IBM Heron~r2 campaigns ($10$ jobs: exploratory v1, fixed-layout multi-repeat v2 with exact $3.000\times$ post-transpilation $\mathrm{CZ}$ folding and ZNE $\lambda$-sensitivity, and a dedicated frozen-preparation interleaved single-block certification campaign v3 featuring un-post-selected $8$-qubit certification and $9$-qubit $Z$-hook flag checks) plus an all-to-all trapped-ion execution on \texttt{IonQ Forte Enterprise} ($2$ jobs, $32\;\mathrm{CNOT}$s vs.\ $125$--$136\;\mathrm{CZ}$ on heavy-hex).
\end{enumerate}

\section{Theoretical Framework}

\subsection{The $\llbracket 8,3,2 \rrbracket$ Color Code and Transversal Logical Gates}

The $\llbracket 8,3,2 \rrbracket$ 3D color code~\cite{campbell2016smallest,kubica2015unfolding} places physical qubits on the eight vertices $v=(b_0,b_1,b_2)\in\mathbb{F}_2^3$ ($v = 4b_0 + 2b_1 + b_2$) of a cube. Its stabilizer group has one weight-8 $X$-stabilizer $S_X = X^{\otimes 8}$ and four independent $Z$-stabilizers spanning the self-dual Reed--Muller code $\mathrm{RM}(1,3)$:
\begin{align}
  S_{Z,0} &= Z^{\otimes 8}, & S_{Z,1} &= Z_{\{4,5,6,7\}}, \nonumber\\
  S_{Z,2} &= Z_{\{2,3,6,7\}}, & S_{Z,3} &= Z_{\{1,3,5,7\}}.
\end{align}
The logical $X$ operators are weight-4 faces ($d_X = 4$):
\begin{equation}
  X_{L,0} = X_{\{4,5,6,7\}},\;\; X_{L,1} = X_{\{2,3,6,7\}},\;\; X_{L,2} = X_{\{1,3,5,7\}},
\end{equation}
and the logical $Z$ operators are weight-2 edges ($d_Z = 2$):
\begin{equation}
  Z_{L,0} = Z_{\{3,7\}},\;\; Z_{L,1} = Z_{\{5,7\}},\;\; Z_{L,2} = Z_{\{6,7\}}.
\end{equation}
Applying $T$ to even-weight vertices $\{0,3,5,6\}$ and $T^\dagger$ to odd-weight vertices $\{1,2,4,7\}$ implements an exact transversal logical $\mathrm{CCZ}_L = \mathrm{diag}(1,1,1,1,1,1,1,-1)$ (verified algebraically to $2.22\times 10^{-16}$ with zero subspace leakage). Starting from $\lvert +\rangle_L^{\otimes 3} = \frac{1}{4}\sum_{x\in\mathrm{RM}(1,3)}\lvert x\rangle$ (a $12$-$\mathrm{CNOT}$ encoder), transversal $T/T^\dagger$ prepares $\lvert G_{\mathrm{CCZ}}\rangle_L = \mathrm{CCZ}_L\lvert +\rangle_L^{\otimes 3}$.

\subsection{Separable Counterexample and Analytic Stabilizer Bounds for Two-Copy Bell Magic}

Given two identical copies $\rho \otimes \rho$ of a three-qubit state $\rho$, applying transversal $\mathrm{CNOT}$ from copy~1 to copy~2 followed by $X$ readout on copy~1 ($x\in\mathbb{F}_2^3$) and $Z$ readout on copy~2 ($z\in\mathbb{F}_2^3$) samples the 64-outcome Bell distribution $p(x,z)$. Its collision probability yields the Bell stabilizer purity $\Pi_{\mathrm{Bell}} = 8\sum_{x,z} p(x,z)^2 = \frac{1}{8}\sum_{P\in\mathcal{P}_3} \langle P\rangle^4$, which holds for any real or complex, pure or mixed state $\rho$ under factorized identical copies, while the swap-test expectation gives the state purity $\gamma = \mathrm{Tr}(\rho^2) = \sum_{x,z}(-1)^{x\cdot z} p(x,z)$. Defining $H_{\mathrm{Bell}}(\rho) = -\log_2 \Pi_{\mathrm{Bell}}$ and $S_2(\rho) = -\log_2 \gamma$, the purity-normalized diagnostic~\cite{haug2023scalable} is
\begin{equation}\label{eq:w2}
  \mathcal{W}_2(\rho_{12}) = H_{\mathrm{Bell}}(\rho_{12}) - 2 S_2(\rho_{12}) = -\log_2\!\left(\frac{\Pi_{\mathrm{Bell}}}{\gamma^2}\right)
\end{equation}
whenever $\gamma = \sum_{x,z}(-1)^{x\cdot z} p(x,z) \neq 0$ (reducing to $\gamma = \mathrm{Tr}(\rho\sigma)$ on any factorized product $\rho_{12} = \rho\otimes\sigma$, and to $\mathrm{Tr}(\rho^2)$ on identical copies $\rho\otimes\rho$, for which we also write $\mathcal{W}_2(\rho)$).
For ideal $\lvert G_{\mathrm{CCZ}}\rangle^{\otimes 2}$, $p(0,0) = 1/8$, $p(x,z) = 1/32$ for all $28$ pairs with $z\ne 0$ and $x\cdot z = 0$, and $p(x,z) = 0$ on the remaining $35$ outcomes, giving $\Pi_{\mathrm{Bell}} = 11/32$, $\gamma = 1$, and $\mathcal{W}_2 = \log_2(32/11) \approx 1.540568\,$bits. For any \emph{pure} stabilizer state $\lvert\psi\rangle\in\mathrm{STAB}_3$, $\mathcal{W}_2 = 0$.

Two fundamental obstructions govern when an observed Bell histogram certifies logical magic. First, even restricting to identical states on both blocks in each shot, classical shot-by-shot correlations between blocks completely defeat Bell-histogram certification:

\begin{proposition}[Separable-stabilizer counterexample]\label{prop:counterexample}
Let $\{G_A\}$ range over all $8$ simple $3$-vertex graphs with hollow symmetric binary adjacency matrices $A\in\mathbb{F}_2^{3\times 3}$, and let $\lvert G_A\rangle \in \mathrm{STAB}_3$ be the corresponding stabilizer graph states. The separable, magic-free mixture of identical stabilizer pairs
\begin{equation}
  \rho_{12}^{\mathrm{sep}} = \frac{1}{8}\sum_{A} \lvert G_A\rangle\langle G_A\rvert \otimes \lvert G_A\rangle\langle G_A\rvert
\end{equation}
produces the exact same $64$-outcome Bell distribution as $\lvert G_{\mathrm{CCZ}}\rangle^{\otimes 2}$ ($p(0,0)=1/8$, $p(x,z)=1/32$ for $z\ne 0$ and $x\cdot z=0$, $0$ otherwise), hence attaining $\mathcal{W}_2 = \log_2(32/11)$ and swap-test expectation $\gamma = 1$.
\end{proposition}

\noindent\emph{Proof.} For any fixed graph state $\lvert G_A\rangle$, conjugating the paired stabilizer generators $(X_i \prod_j Z_j^{A_{ij}})\otimes I$ and $(X_i \prod_j Z_j^{A_{ij}})\otimes (X_i \prod_j Z_j^{A_{ij}})$ by transversal $\mathrm{CNOT}_{1\to 2}^{\otimes 3}$ maps $X_i^{(1)} \mapsto X_i^{(1)} X_i^{(2)}$ and $Z_j^{(2)} \mapsto Z_j^{(1)} Z_j^{(2)}$, constraining the two-copy Bell measurement ($X$ on copy~1, $Z$ on copy~2) to be uniform ($1/8$) over the $8$ outcomes $\{(Az, z) : z\in\mathbb{F}_2^3\}$. For $z=0$, $Az=0$ for all $8$ graphs, giving $p(0,0)=1/8$. For any fixed $z\ne 0$, $z^T A z = 0\pmod 2$ because $A$ is symmetric with zero diagonal, so $Az \in z^\perp$; as the $3$ off-diagonal bits of $A$ vary uniformly over $\mathbb{F}_2^3$, the map $A\mapsto Az$ is linear with a $2$-element kernel and therefore hits each of the $4$ vectors in $z^\perp$ exactly twice, giving $p(x,z) = \frac{1}{8}\cdot\frac{2}{8} = \frac{1}{32}$ for all $28$ pairs with $z\ne 0$ and $x\cdot z = 0$ (verified numerically to $1.4\times 10^{-17}$). \hfill$\square$

Proposition~\ref{prop:counterexample} establishes an exact diagnostic ambiguity without attributing that mechanism to hardware: certifying magic from a Bell histogram requires factorized copies ($\rho_{12} = \rho\otimes\sigma$) on the measured state. Even for arbitrary factorized products of (possibly distinct) stabilizer mixtures, however, $\mathcal{W}_2$ is non-zero, and we bound it analytically:

\begin{lemma}[Analytic stabilizer-mixture bounds for $\mathcal{W}_2$ under $\rho\otimes\sigma$]\label{lem:w2bound}
Let $\mathrm{conv}(\mathrm{STAB}_3)$ be the convex hull of all $1{,}080$ pure three-qubit stabilizer states. For any factorized product state $\rho\otimes\sigma$ with $\rho,\sigma\in\mathrm{conv}(\mathrm{STAB}_3)$ (not necessarily identical), the Bell diagnostic satisfies
\begin{align}
  \log_2(1.35) &\le \sup_{\rho,\sigma\in\mathrm{conv}(\mathrm{STAB}_3)} \mathcal{W}_2(\rho\otimes\sigma) \nonumber\\
  &\le \log_2 f(s^*) < \log_2\!\left(\frac{49}{36}\right),
\end{align}
with $\log_2(1.35) \approx 0.4330\,$bits attained at $\rho = \sigma = \frac{1}{2}(\lvert 000\rangle\langle 000\rvert + \lvert +++\rangle\langle +++\rvert)$ and $\log_2 f(s^*) = 0.442116\ldots < 0.4422 < 0.4448\,$bits, where $f(s) = \frac{(1+s)^2}{8(1 + s^3/49)} = \frac{49(1+s)^2}{8(49 + s^3)}$ and $s^*\approx 3.7971$ is the unique positive root of $s^3 + 3s^2 - 98 = 0$.
\end{lemma}

\noindent\emph{Proof.} For $\rho=\sigma=\rho_{\mathrm{mix}}$, $\langle I^{\otimes 3}\rangle = 1$, $14$ non-identity Paulis have $\langle P\rangle = 1/2$, and all others vanish, giving $\gamma = 4.5/8$, $\Pi_{\mathrm{Bell}} = 1.875/8$, and $\mathcal{W}_2(\rho_{\mathrm{mix}}\otimes\rho_{\mathrm{mix}}) = \log_2(1.35)\approx 0.4330\,$bits. For the upper bound on any $\rho\otimes\sigma$, let $a_P = \langle P\rangle_\rho$, $b_P = \langle P\rangle_\sigma$, and $c_P = \sqrt{|a_P b_P|}$. Every pure $\lvert\psi\rangle\in\mathrm{STAB}_3$ has $\sum_{P\ne I}|\langle P\rangle_\psi| = 7$, so convexity gives $\sum_{P\ne I}|a_P| \le 7$ and $\sum_{P\ne I}|b_P| \le 7$; Cauchy--Schwarz then implies $L_1 := \sum_{P\ne I} c_P \le \sqrt{7\cdot 7} = 7$. Setting $s = \sum_{P\ne I} c_P^2 \in [0,7]$ and $Q = \sum_{P\ne I} c_P^4 = \sum_{P\ne I} a_P^2 b_P^2$, H\"older's inequality with exponents $(3, 3/2)$ gives $s = \sum_{P\ne I} c_P^{2/3} c_P^{4/3} \le L_1^{2/3} Q^{1/3}$, hence $Q \ge s^3/49$. Since the swap expectation satisfies $|\gamma| = |\mathrm{Tr}(\rho\sigma)| = \frac{1}{8}|1 + \sum_{P\ne I} a_P b_P| \le \frac{1}{8}(1 + s)$ while $\Pi_{\mathrm{Bell}} = \frac{1}{8}(1 + Q)$, Eq.~\eqref{eq:w2} yields $2^{\mathcal{W}_2(\rho\otimes\sigma)} = \frac{\gamma^2}{\Pi_{\mathrm{Bell}}} \le \frac{(1+s)^2}{8(1+Q)} \le f(s)$. Differentiating gives $f'(s) = \frac{49(1+s)(98 - 3s^2 - s^3)}{8(49+s^3)^2}$, which vanishes uniquely on $(0,7)$ at $s^*\approx 3.7971$, yielding $2^{\mathcal{W}_2(\rho\otimes\sigma)} \le f(s^*) \approx 1.3586 < 49/36 \approx 1.3611$, i.e., $\mathcal{W}_2(\rho\otimes\sigma) \le \log_2 f(s^*) < 0.4422\,$bits. \hfill$\square$

Lemma~\ref{lem:w2bound} closes the mixed-stabilizer gap analytically for arbitrary factorized \emph{logical} products $\rho_L\otimes\sigma_L$: any $\mathcal{W}_2 > 0.4422\,$bits (the conservative operational threshold above $\log_2 f(s^*) = 0.442116\ldots$) rigorously certifies non-stabilizerness provided the \emph{measured (post-selected) logical two-copy state} factorizes as $\rho_L\otimes\sigma_L$. Crucially, however, in the 16-qubit encoded Bell protocol, measuring $S_X$ on block~1 and $4\,S_Z$ on block~2 after transversal $\mathrm{CNOT}_{1\to 2}^{\otimes 8}$ accepts whenever the two blocks share \emph{equal} syndromes ($s_X^{(1)}=s_X^{(2)}$ and $s_Z^{(1)}=s_Z^{(2)}$), including matching non-trivial syndromes. Consequently, pre-measurement physical factorization $\rho_{\mathrm{phys}}\otimes\rho_{\mathrm{phys}}$ alone does \emph{not} enforce post-selected logical factorization: encoding the eight stabilizer graph states of Proposition~\ref{prop:counterexample} into eight distinct syndrome sectors and preparing the identical uniform mixture independently on each physical block yields $1/8 = 12.5\%$ acceptance, and conditioning on equal syndromes reproduces the exact correlated mixture $\rho_{12}^{\mathrm{sep}}$ ($\gamma=1$, $\mathcal{W}_2 = 1.540568\,$bits). Moreover, encoding just two stabilizer graph states (the empty graph $\lvert G_0\rangle$ across two syndromes and a single-edge graph $\lvert G_1\rangle$ on a third syndrome, with weights satisfying $w_0^2+w_2^2=w_1^2=0.206$) into an independent physical product $\rho_{\mathrm{phys}}\otimes\rho_{\mathrm{phys}}$ achieves exactly $41.2\%$ acceptance (matching \texttt{ibm\_fez}) while yielding post-selected $\mathcal{W}_2 = \log_2(8/5) \approx 0.6781\,$bits $> 0.4422\,$bits (verified in \texttt{review\_audit/v8\_sector\_verify.py}; its Bell histogram differs from the hardware data). Therefore, throughout this work we present post-selected 16-qubit Bell $\mathcal{W}_2$ strictly as a \emph{diagnostic conditional on post-selected logical factorization $\rho_L\otimes\sigma_L$} (not an unconditioned physical certificate from pre-measurement independence), and anchor our unconditioned hardware magic certification in the un-post-selected 8-qubit single-block protocol below. Below, we refer to the directly measured quantity $\hat{\gamma} = \sum_{x,z}(-1)^{x\cdot z}\hat{p}(x,z)$ as the empirical \emph{swap-test expectation}, reserving ``logical purity'' for its interpretation $\mathrm{Tr}(\rho_L^2)$ under factorized identical logical copies $\rho_L\otimes\rho_L$. Moreover, coherent local phase over-rotations $R_z(\theta)^{\otimes 3}$ on $\lvert G_{\mathrm{CCZ}}\rangle$ can raise $\mathcal{W}_2$ above $1.5406\,$bits (e.g., $1.571$ at $\theta=0.05$, $1.646$ at $\theta=0.10$), so $1.5406\,$bits is the ideal target for $\lvert G_{\mathrm{CCZ}}\rangle$, not a universal upper bound.

\subsection{Single-Block Pauli Bases versus Two-Copy Bell Readout}

We next characterize single-block Pauli certification without a purity promise (under a purity promise, $X^{\otimes 3}$ alone suffices because every pure state in $\mathrm{STAB}_3$ has a flat $X^{\otimes 3}$ distribution, whereas $\lvert G_{\mathrm{CCZ}}\rangle$ gives $(9/16, 1/16 \times 7)$).

\begin{theorem}[Single-block LP and 32-syndrome-sector certification boundary]\label{thm:lp}
For a fixed set of Pauli measurement bases, define the depolarizing robustness $p^* := \min\{p \in [0,1] : (1-p)\mathbf{p}_{\mathrm{CCZ}} + p\,\mathbf{u} \in \mathrm{conv}(\mathrm{STAB}_3)\}$, where $\mathbf{p}_{\mathrm{CCZ}}$ and $\mathbf{u}$ are the concatenated probability vectors of $\lvert G_{\mathrm{CCZ}}\rangle$ and the uniform distribution across those bases. Without a purity promise, the measurement statistics of $\lvert G_{\mathrm{CCZ}}\rangle$ in the uniform Pauli bases $\{X^{\otimes 3}\}$, $\{X^{\otimes 3}, Z^{\otimes 3}\}$, and $\{X^{\otimes 3}, Z^{\otimes 3}, Y^{\otimes 3}\}$ are exactly reproducible by convex mixtures in $\mathrm{conv}(\mathrm{STAB}_3)$ ($p^* = 0$). By contrast, mixed $X/Z$ bases certify $\lvert G_{\mathrm{CCZ}}\rangle \notin \mathrm{conv}(\mathrm{STAB}_3)$ with $p^* = 1/3$ for $\{X^{\otimes 3}, XZZ\}$ or $\{XZZ, ZXZ, ZZX\}$, and $p^* = 1/2$ for $\{X^{\otimes 3}, XZZ, ZXZ, ZZX\}$. Furthermore, for the three-context nonlinear stabilizer win rate $\bar{w} = \frac{1}{3}[P(x_0 = z_1 z_2 \mid XZZ) + P(x_1 = z_0 z_2 \mid ZXZ) + P(x_2 = z_0 z_1 \mid ZZX)]$, the exact maximum over all $1{,}080$ states in $\mathrm{STAB}_3$ is $\bar{w}_{\mathrm{STAB}} = 5/6 \approx 0.8333$, whereas ideal $\lvert G_{\mathrm{CCZ}}\rangle$ achieves $\bar{w} = 1$. Extending to the $8$-qubit physical $\llbracket 8,3,2 \rrbracket$ product decoder (without post-selection, including shots outside the codespace), every decoded observable across $\{XXX, XZZ, ZXZ, ZZX\}$ commutes with all five code stabilizers ($S_X$ and $4\,S_Z$), so the projective syndrome-decoherence channel $\mathcal{D}(\rho) = \sum_{s\in\mathbb{F}_2^5}\Pi_s \rho \Pi_s$ preserves all four-context measurement statistics and maps any pure $8$-qubit stabilizer state $\lvert\psi\rangle\in\mathrm{STAB}_8$ (and hence any mixture in $\mathrm{conv}(\mathrm{STAB}_8)$) into a convex combination of sector stabilizer states across the $2^5 = 32$ syndrome sectors; accounting for the exact sign flips between differing physical $Z_L$ representatives across contexts in non-trivial syndrome sectors, the maximum win rate remains $\bar{w} = 5/6$ in every single syndrome sector.
\end{theorem}

\noindent\emph{Proof.} By exact rational linear programming and direct enumeration over all $1{,}080$ states in $\mathrm{STAB}_3$ and across all $32 \times 1{,}080 = 34{,}560$ syndrome-sector stabilizer vertices ($827$ unique $32$-component probability vertices, verified in the archived audit suite); in the chosen syndrome basis, $8$ of the $32$ sectors have six saturating stabilizer states and $24$ sectors have two, with exact maximum $\bar{w} = 5/6$ in every sector. \hfill$\square$

A single $\llbracket 8,3,2 \rrbracket$ block supports single-qubit product readout of all three mixed bases while retaining one weight-4 $Z$-check in each: $XZZ$ measures $X$ on $\{4,5,6,7\}$ and $Z$ on $\{0,1,2,3\}$ (yielding $X_{L,0}$, $Z_{L,1}=Z_{\{1,3\}}$, $Z_{L,2}=Z_{\{2,3\}}$, and face check $Z_{\{0,1,2,3\}}$); $ZXZ$ measures $X$ on $\{2,3,6,7\}$ and $Z$ on $\{0,1,4,5\}$ ($Z_{L,0}=Z_{\{1,5\}}$, $X_{L,1}$, $Z_{L,2}=Z_{\{4,5\}}$, check $Z_{\{0,1,4,5\}}$); and $ZZX$ measures $X$ on $\{1,3,5,7\}$ and $Z$ on $\{0,2,4,6\}$ ($Z_{L,0}=Z_{\{2,6\}}$, $Z_{L,1}=Z_{\{4,6\}}$, $X_{L,2}$, check $Z_{\{0,2,4,6\}}$). Thus one 8-qubit block suffices for qualitative magic certification via $\bar{w} > 5/6$, whereas the 16-qubit two-copy protocol provides a \emph{quantitative} estimator of $\mathcal{W}_2$ with full $S_X$ and $4\,S_Z$ syndrome detection.

\subsection{$Z$-Hook Flag Verification and Exhaustive Fault Audit}

Because $d_Z = 2$, a single $Z$ fault on a $\mathrm{CNOT}$ during naive encoding can spread into a weight-2 logical $Z_L$ error undetectable by $S_X$. We reorder the $12$-$\mathrm{CNOT}$ encoder so that every weight-2 $Z$ hook error anticommutes with $S' = X_0 X_3 X_5 X_6$, measured by an ancilla flag qubit ($9$ qubits total, $16$ $\mathrm{CNOT}$s in all-to-all) prior to the transversal $T/T^\dagger$ layer.

Exhaustive single-fault injection (Table~\ref{tab:faults}, inserting every non-identity Pauli after every gate plus preparation and readout flips) shows that the flag qubit removes \emph{all} malignant $Z$-only faults ($8 \to 0$) and halves the leading-order post-selected TVD coefficient $\kappa$ ($1.758 \to 0.869$), while leaving $57$ malignant $X/Y$-containing faults (an $X$ error before transversal $T/T^\dagger$ conjugates into $X(I \pm iZ)/\sqrt{2}$, whose $Z$ branch pairs into a weight-2 logical $Z$). Hence the 9-qubit circuit is \emph{$Z$-hook flag-verified}, not fully fault-tolerant (logical error remains $O(p)$). Similarly, the unflagged 16-qubit circuit retains $16$ $Z$-only and $6$ $X/Y$ malignant single faults ($\kappa = 0.917$), and heavy-hex $\mathrm{SWAP}$s act inside blocks, so transversality holds at the logical gate and readout level rather than physically after routing.

\begin{table}[t]
\centering
\caption{Exhaustive single-fault injection on ideal all-to-all $\llbracket 8,3,2 \rrbracket$ circuits (\texttt{review\_audit/ft\_audit.py}). Readout flips are always detected; $\kappa$ is the leading-order post-selected TVD coefficient ($\mathrm{TVD} \approx \kappa p$).}
\label{tab:faults}
\footnotesize\setlength{\tabcolsep}{4pt}
\resizebox{\columnwidth}{!}{%
\begin{tabular}{@{}lcccc@{}}
\toprule
Circuit & Events & Malig.\ $Z$-only & Malig.\ $X/Y$ & $\kappa$ \\
\midrule
8q (no flag) & 256 & 8 / 56 & 87 / 192 & 1.758 \\
9q ($Z$-hook flag) & 324 & 0 / 70 & 57 / 245 & 0.869 \\
16q Bell (no flag) & 608 & 16 / 128 & 6 / 464 & 0.917 \\
\bottomrule
\end{tabular}%
}
\end{table}

\section{Equal-Shot-Budget Simulation Benchmark}

In vectorized Monte Carlo simulation (\texttt{bell\_16q\_magic.py}, $N=10{,}000$ total shots per method, $5$ trials, $p_1 = p_2/10$, $p_{\mathrm{meas}} = p_2$, including depolarizing noise on inter-block transversal $\mathrm{CNOT}$s), we compare raw physical 6-qubit $\mathrm{CCZ}$, linear ZNE ($5{,}000 + 5{,}000$ shots at scales $1$ and $3$), non-circular near-Clifford CDR ($5{,}000$ training shots across $10$ circuits with $T$-count $\in\{0,1,2\}$ plus $5{,}000$ target shots), and 16-qubit $\llbracket 8,3,2 \rrbracket$ ($10{,}000$ raw shots paying the $1/p_{\mathrm{accept}}$ variance penalty). Note that the simulation and small-$N$ trapped-ion analyses use an unbiased U-statistic for $\gamma^2$, whereas the high-shot IBM v1/v2 analyses use the plug-in $\hat{\gamma}^2$ (verified to agree within $<0.001\,$bits across all hardware datasets).

\begin{figure*}[t]
  \centering
  \includegraphics[width=0.96\textwidth]{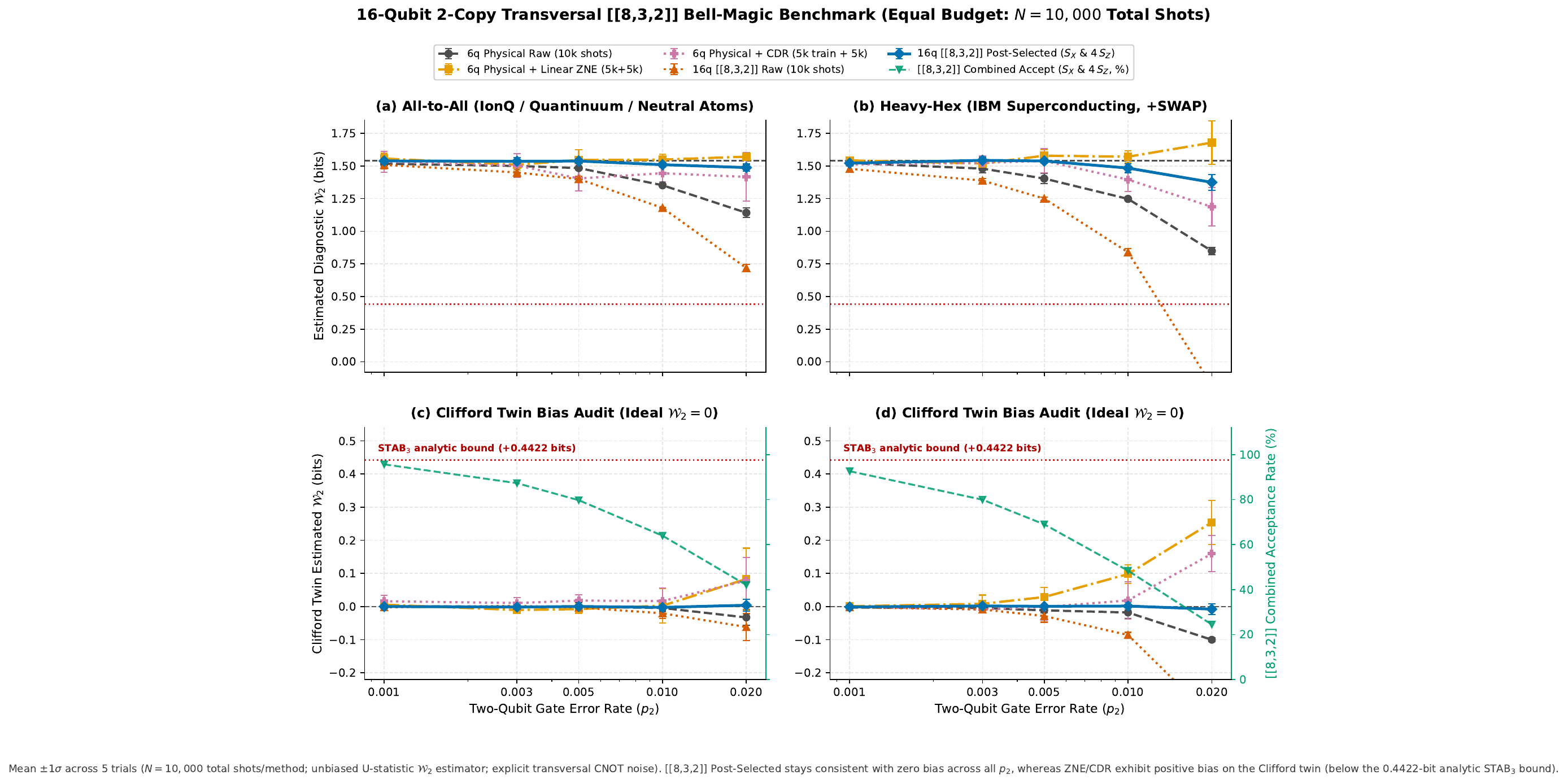}
  \caption{Equal-shot-budget ($N=10{,}000$, $\pm 1\sigma$ over $5$ trials) depolarizing simulation of two-copy $\mathcal{W}_2$ comparing raw physical 6-qubit $\mathrm{CCZ}$, linear ZNE, near-Clifford CDR, and 16-qubit $\llbracket 8,3,2 \rrbracket$ under all-to-all and simplified heavy-hex models, with Clifford-twin bias (against the conservative $0.4422$-bit analytic $\mathrm{STAB}_3$ bound from Lemma~\ref{lem:w2bound}) and combined acceptance rates.}
  \label{fig:sim16q}
\end{figure*}

Across $p_2 \in [0.001, 0.020]$ (Fig.~\ref{fig:sim16q}), post-selected $\llbracket 8,3,2 \rrbracket$ tracks from $1.539$ to $1.488\,$bits (all-to-all, acceptance $95.7\% \to 42.0\%$) and from $1.522$ to $1.375\,$bits (simplified heavy-hex model, acceptance $24.5\%$ at $p_2=0.02$), outperforming raw physical ($1.517 \to 1.142$ all-to-all; $1.523 \to 0.849$ heavy-hex) and CDR ($1.533 \to 1.416$ all-to-all; $1.187$ heavy-hex at $p_2=0.02$). Under exact noise scaling in simulation, linear ZNE achieves smaller absolute bias than $\llbracket 8,3,2 \rrbracket$ at $p_2 = 0.01$ and $0.02$ (heavy-hex $|\mathrm{bias}| = 0.030$ vs.\ $0.056$ at $p_2=0.01$, and $0.138$ vs.\ $0.166$ at $p_2=0.02$), while overshooting $1.5406$ to $1.571$ (all-to-all) and $1.679$ (heavy-hex). Because the simplified heavy-hex model uses $32$ extra identity $\mathrm{CNOT}$ pairs ($64$ total vs.\ $125$--$136\;\mathrm{CZ}$ on hardware) without $\mathrm{SWAP}$ error spreading, and stochastic Pauli noise enforces $\mathcal{W}_2 \le 0$ on Clifford twins by Cauchy--Schwarz, direct hardware testing is essential.

\section{Hardware Experiments on IBM Heron~r2}

We performed three hardware campaigns totaling \textbf{ten auditable jobs} on two 156-qubit IBM Heron~r2 processors (\texttt{ibm\_fez} and \texttt{ibm\_kingston}, \texttt{optimization\_level=3}): (i) an \textbf{exploratory single-job campaign (v1)} of $12$ circuits per chip ($4{,}096$ shots/circuit; \texttt{dc658i2nj2vs73dmafu0}, \texttt{dc659rts2omc738hi0hg}), (ii) our \textbf{primary fixed-layout ZNE-vs-QED campaign (v2)} of $18$ circuits $\times 3$ back-to-back jobs per chip ($4{,}096$ shots/circuit; \texttt{dc6q3d2nj2vs73dn7kg0}, \texttt{dc6q3dinj2vs73dn7kh0}, \texttt{dc6q3dthdvas73bss8ag} on \texttt{ibm\_fez}; \texttt{dc6q3dqnj2vs73dn7ki0}, \texttt{dc6q3edhdvas73bss8cg}, \texttt{dc6q3emq4uuc73ac0ohg} on \texttt{ibm\_kingston}), and (iii) a \textbf{frozen-preparation interleaved single-block certification campaign (v3)} of $48$ interleaved circuits per chip ($4\times 1{,}024 = 4{,}096$ shots/context; \texttt{dc84hatpv6mc73bti0kg} on \texttt{ibm\_fez}, \texttt{dc84hulpv6mc73bti1ig} on \texttt{ibm\_kingston}).

\subsection{Primary Fixed-Layout Multi-Repeat Campaign (v2)}

In v2 (\texttt{run\_ibm\_832\_v2\_fixed\_layout.py}), each scale-3 circuit is folded \emph{after} transpilation in place on the frozen physical \texttt{initial\_layout}, guaranteeing $r_{\mathrm{CZ}} = 3.000$ in two-qubit gate count ($30 \to 90\;\mathrm{CZ}$ on \texttt{ibm\_fez} with identical $30\;\mathrm{CZ}$ 6q twin; $26 \to 78\;\mathrm{CZ}$ on \texttt{ibm\_kingston}). Because transpiler barriers on the Clifford twin ($T/T^\dagger \to S/S^\dagger$, preparing $\lvert +++\rangle$) occasionally prevent gate cancellations, the twins are \emph{not} strictly $\mathrm{CZ}$-matched on \texttt{ibm\_kingston} ($30$ vs.\ $26\;\mathrm{CZ}$ on 6q; $9$ vs.\ $7$ on 3q; $147$ vs.\ $136$ on 16q) or on \texttt{ibm\_fez} 16q ($128$ vs.\ $125\;\mathrm{CZ}$). Across the three back-to-back repeats per chip, $\chi^2$ homogeneity tests over all $18$ circuits confirm shot-noise consistency (mean $\chi^2/\mathrm{dof} = 0.97$ on \texttt{ibm\_fez}, $0.98$ on \texttt{ibm\_kingston}; KS $p = 0.59$ and $0.81$), so the three jobs pool cleanly into $12{,}288$ raw shots/circuit ($24{,}576$ total shots for two-scale ZNE).

\begin{figure*}[t]
  \centering
  \includegraphics[width=0.98\textwidth]{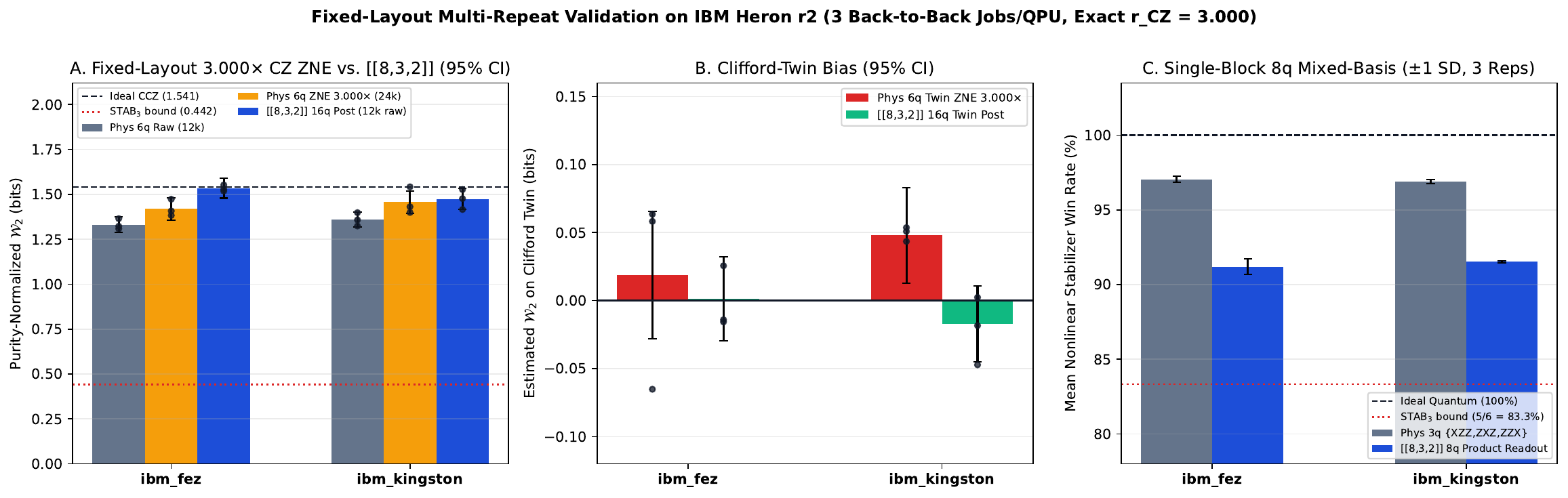}
  \caption{Primary fixed-layout campaign on IBM Heron~r2 ($3$ back-to-back jobs/QPU, pooled $12{,}288$ raw shots/circuit, $r_{\mathrm{CZ}} = 3.000$; black dots show individual job estimates). \textbf{(A)} Pooled $\mathcal{W}_2$ ($\pm 95\%$ bootstrap CI, $2{,}000$ replicates) with ideal target ($1.541$) and analytic $\mathrm{STAB}_3$ bound ($0.4422$). \textbf{(B)} Clifford-twin bias ($\pm 95\%$ CI). \textbf{(C)} Single-block 8-qubit mixed-basis $\{XZZ, ZXZ, ZZX\}$ win rate ($\pm 1\;\mathrm{SD}$ across $3$ repeats) vs.\ 3-qubit physical readout and the exact $5/6 = 83.33\%$ stabilizer bound (under common preparation).}
  \label{fig:hw_v2}
\end{figure*}

\begin{table*}[t]
\centering
\caption{Primary fixed-layout v2 campaign ($3$ back-to-back jobs/QPU, pooled $12{,}288$ raw shots/circuit; two-scale ZNE uses $24{,}576$ shots and $30+90=120$ / $26+78=104\;\mathrm{CZ}$ per shot pair vs.\ $125$ / $136\;\mathrm{CZ}$ for $\llbracket 8,3,2 \rrbracket$, i.e., $1.04\times$ / $1.31\times$ cumulative $\mathrm{CZ}$ executions, and $1.61\times$ / $2.18\times$ qubit-depth-shot spacetime volume). Pooled $\mathcal{W}_2$ reports $\pm 95\%$ bootstrap CI ($2{,}000$ replicates); $z$ is the two-sample test of $\llbracket 8,3,2 \rrbracket$ minus each ZNE model. Calibration-based $\lambda_{\mathrm{eff}} = (3 e_{\mathrm{CZ}} + e_{\mathrm{RO}})/(e_{\mathrm{CZ}} + e_{\mathrm{RO}}) \approx 1.88$ reflects unscaled readout error ($\sim 56\%$ of the 6q error budget). On \texttt{ibm\_kingston}, the 6q Clifford twin uses $30\to 90\;\mathrm{CZ}$ vs.\ $26\to 78\;\mathrm{CZ}$ for $\mathrm{CCZ}$ ($+15\%$).}
\label{tab:hw_v2}
\small\setlength{\tabcolsep}{5pt}
\resizebox{\textwidth}{!}{%
\begin{tabular}{@{}lcccc@{}}
\toprule
Protocol / ZNE Model & \texttt{ibm\_fez} $\mathcal{W}_2$ (bits) & $z$ vs.\ $\llbracket 8,3,2 \rrbracket$ & \texttt{ibm\_kingston} $\mathcal{W}_2$ (bits) & $z$ vs.\ $\llbracket 8,3,2 \rrbracket$ \\
\midrule
Phys 6q Raw ($\mathrm{CCZ}$, 12k shots) & $1.331 \pm 0.042$ & $+5.65$ & $1.360 \pm 0.042$ & $+3.16$ \\
Phys 6q ZNE linear, $\lambda = 3$ (24k) & $1.419 \pm 0.062$ & $+2.68$ & $1.457 \pm 0.061$ & $+0.40$ \\
Phys 6q ZNE $\exp(\to 0)$, $\lambda = 3$ & $1.428 \pm 0.068$ & $+2.36$ & $1.468 \pm 0.069$ & $+0.14$ \\
Phys 6q ZNE $\exp(\to 1/8)$, $\lambda = 3$ & $1.424 \pm 0.071$ & $+2.38$ & $1.458 \pm 0.072$ & $+0.36$ \\
Phys 6q ZNE linear, $\lambda_{\mathrm{eff}} = 1.88$ (calib.) & $1.523 \pm 0.089$ & $+0.20$ & $1.573 \pm 0.085$ & $-1.89$ \\
Phys 6q ZNE linear, $\lambda = r_{\mathrm{depth}} = 1.57$ & $1.618 \pm 0.115$ & $-1.29$ & $1.675 \pm 0.107$ & $-3.26$ \\
\textbf{$\llbracket 8,3,2 \rrbracket$ 16q Post-sel.\ (12k raw; 41.2\% / 41.5\%)} & $\mathbf{1.534 \pm 0.056}$ & --- & $\mathbf{1.474 \pm 0.057}$ & --- \\
\midrule
Phys 6q ZNE linear, $\lambda = 3$ (Twin) & $+0.019 \pm 0.046$ & --- & $+0.048 \pm 0.035$ & --- \\
\textbf{$\llbracket 8,3,2 \rrbracket$ 16q Post-sel.\ (Twin)} & $\mathbf{+0.001 \pm 0.030}$ & --- & $\mathbf{-0.017 \pm 0.028}$ & --- \\
\bottomrule
\end{tabular}%
}
\end{table*}

Table~\ref{tab:hw_v2} and Fig.~\ref{fig:hw_v2} summarize three main results:
\begin{enumerate}
    \item \textbf{Two-copy $\mathcal{W}_2$ accuracy and $\lambda$-sensitivity.} Post-selected 16-qubit $\llbracket 8,3,2 \rrbracket$ reaches $\mathcal{W}_2 = 1.534 \pm 0.056\,$bits ($-0.25\,\mathrm{SE}$ from ideal $1.5406$, between-repeat SD $0.017$, $125\;\mathrm{CZ}$) on \texttt{ibm\_fez} and $1.474 \pm 0.057\,$bits ($-2.3\,\mathrm{SE}$, SD $0.055$, $136\;\mathrm{CZ}$) on \texttt{ibm\_kingston}, with joint acceptance $0.412$ vs.\ marginal product $0.340$ (\texttt{ibm\_fez}) and $0.415$ vs.\ $0.348$ (\texttt{ibm\_kingston}). The $0.059$-bit difference between \texttt{ibm\_fez} and \texttt{ibm\_kingston} is not statistically significant ($z = 1.46$; the saved calibration snapshot actually favors \texttt{ibm\_kingston}'s 16q layout with median $\mathrm{CZ}$ error $0.0016$ vs.\ $0.0024$ on \texttt{ibm\_fez}, so we do not interpret the gap). Against \textbf{gate-folded ZNE at $\lambda = 3$ without readout mitigation}, $\llbracket 8,3,2 \rrbracket$ achieves a higher $\mathcal{W}_2$ estimate ($z = +2.68$ / $+2.36$) and smaller absolute error relative to the ideal target $1.5406\,$bits on \texttt{ibm\_fez}: evaluating the direct pooled-histogram accuracy gain $|\mathcal{W}_2^{\mathrm{ZNE}}-\mathcal{W}_2^{\mathrm{ideal}}| - |\mathcal{W}_2^{\llbracket 8,3,2 \rrbracket}-\mathcal{W}_2^{\mathrm{ideal}}|$ alongside a $20{,}000$-replicate pooled-histogram multinomial bootstrap (\texttt{review\_audit/v8\_sector\_verify.py}, \texttt{seed=42}) gives $+0.114\,$bits direct (bootstrap mean $+0.100$, $95\%$ CI $[+0.026, +0.172]\,$bits) on \texttt{ibm\_fez}, versus $+0.017\,$bits direct (bootstrap mean $+0.013$, $95\%$ CI $[-0.071, +0.096]$, $z = +0.40$ / $+0.14$) on \texttt{ibm\_kingston} (no statistically significant difference), while eliminating the consistent positive twin bias of ZNE on \texttt{ibm\_kingston} ($+0.048 \pm 0.035$ vs.\ $-0.017 \pm 0.028$). Resource comparisons depend on the chosen cost metric: $\llbracket 8,3,2 \rrbracket$ uses half of two-scale ZNE's raw shot count ($12{,}288$ vs.\ $24{,}576$), yet incurs $1.04\times$ (\texttt{ibm\_fez}: $125$ vs.\ $30+90$) and $1.31\times$ (\texttt{ibm\_kingston}: $136$ vs.\ $26+78$) as many cumulative two-qubit $\mathrm{CZ}$ executions summed across shots, and $1.61\times$ (\texttt{ibm\_fez}, depth $87$ vs.\ $56+88$) to $2.18\times$ (\texttt{ibm\_kingston}, depth $103$ vs.\ $49+77$) larger qubit-depth-shot spacetime volume. Crucially, $r_{\mathrm{CZ}} = 3.000$ scales $\mathrm{CZ}$ errors only: circuit depth grows by $1.39$--$1.57\times$ and readout error ($\sim 56\%$ of the 6q calibration error budget: $55.8\%$ on \texttt{ibm\_fez}, $0.058$ vs.\ $0.046$; $56.2\%$ on \texttt{ibm\_kingston}, $0.048$ vs.\ $0.038$) is unscaled. Evaluating a calibration-based sensitivity analysis at effective scale $\lambda_{\mathrm{eff}} \approx 1.88$ (no readout mitigation was executed; note that $\lambda_{\mathrm{eff}}$ omits 1Q gates, idle $T_1/T_2$ decoherence, and crosstalk, and inflates ZNE CI width to $\pm 0.085$--$0.089$) brings ZNE to $1.523 \pm 0.089$ ($z = +0.20$; direct absolute-error gain $+0.010\,$bits, bootstrap mean $+0.015$, $95\%$ CI $[-0.049, +0.096]\,$bits) on \texttt{ibm\_fez} and $1.573 \pm 0.085$ (direct gain $-0.035\,$bits, bootstrap mean $-0.031$, $95\%$ CI $[-0.109, +0.059]\,$bits) on \texttt{ibm\_kingston}---where ZNE's point estimate is closer to the ideal $1.5406$ ($|\mathrm{err}|=0.032$ vs.\ $0.067$ for $\llbracket 8,3,2 \rrbracket$)---while $\lambda = r_{\mathrm{depth}} = 1.57$ overshoots to $1.618$ / $1.675$. Thus our benchmark supports a specific, scoped conclusion: the \texttt{ibm\_fez} accuracy advantage holds for gate-folded ZNE at $\lambda = 3$ without readout mitigation, and disappears in a calibration-based effective-scale sensitivity analysis ($\lambda_{\mathrm{eff}} \approx 1.88$).
    \item \textbf{Single-block 8-qubit mixed-basis hardware certification (Theorem~\ref{thm:lp}).} On the three mixed contexts $\{XZZ, ZXZ, ZZX\}$, the single-block 8-qubit $\llbracket 8,3,2 \rrbracket$ readout achieves post-selected win rates of $\bar{w} = 91.20 \pm 0.30\%$ ($+51\,\mathrm{SE}$ above the $5/6 = 83.33\%$ stabilizer bound; raw $88.17 \pm 0.33\%$, $+29\,\mathrm{SE}$) on \texttt{ibm\_fez} and $91.53 \pm 0.30\%$ ($+54\,\mathrm{SE}$; raw $88.08 \pm 0.33\%$, $+28\,\mathrm{SE}$) on \texttt{ibm\_kingston}. Evaluating an optimal four-context LP witness trained on repeat~1 against held-out repeats~2--3 yields $+0.699 \pm 0.033$ ($z = 42$; raw $0.523$, $z = 26$) on \texttt{ibm\_fez} and $+0.734 \pm 0.026$ ($z = 56$; raw $0.501$, $z = 38$) on \texttt{ibm\_kingston} (avoiding direct LP feasibility on raw finite-shot frequencies, which trivially gives $p^*=1$ due to shot-noise mismatch on shared marginals). Two crucial caveats apply: (i) the $5/6$ ceiling presupposes a \emph{common state preparation} across contexts (a context-dependent stabilizer preparation could win $100\%$ in each context individually), whereas our four 8-qubit circuits were transpiled separately (different qubit permutations on \texttt{ibm\_fez}; four distinct qubit sets on \texttt{ibm\_kingston}, with $XXX$ on qubits 45--68 and mixed bases on 97--129), so the $>50\,\mathrm{SE}$ separation quantifies statistical confidence conditional on a common-preparation assumption; and (ii) unencoded 3-qubit physical readout wins $97.05\%$ / $96.90\%$, certifying more strongly than the 8-qubit block.
\end{enumerate}

\subsection{Frozen-Preparation Interleaved Single-Block Certification (v3)}

To eliminate both the independent-transpilation caveat of v2 and the copy-factorization requirement of two-copy Bell readout (Proposition~\ref{prop:counterexample}), we executed a dedicated single-block campaign (\texttt{run\_ibm\_v3\_single\_block\_certified.py}, \texttt{review\_audit/v8\_sector\_verify.py}) on \texttt{ibm\_fez} (\texttt{dc84hatpv6mc73bti0kg}) and \texttt{ibm\_kingston} (\texttt{dc84hulpv6mc73bti1ig}). For each of the three circuit families---$3$-qubit physical $\mathrm{CCZ}$ ($7\;\mathrm{CZ}$), unflagged $8$-qubit $\llbracket 8,3,2 \rrbracket$ ($28\;\mathrm{CZ}$), and $9$-qubit $Z$-hook flag-verified $\llbracket 8,3,2 \rrbracket$ ($46\;\mathrm{CZ}$)---we transpiled the state-preparation circuit \emph{once} onto a single frozen physical layout, cloned its ISA instruction prefix \emph{verbatim} across all four contexts $\{XXX, XZZ, ZXZ, ZZX\}$ (asserting byte-for-byte identity before the final barrier and archiving the OpenQASM~3 preparation circuits), and appended only native single-qubit Hadamard gates ($R_z(\pi/2)\,\sqrt{X}\,R_z(\pi/2)$) on the chosen $X$-basis physical qubits. All $48$ circuits ($3$ families $\times 4$ bases $\times 4$ blocks of $1{,}024$ shots, yielding $4{,}096$ shots/context) were submitted in interleaved block order inside a single SamplerV2 job per QPU (note that while circuit submission order is interleaved, IBM Runtime does not expose per-shot hardware execution timestamps to verify internal scheduling order).

Our cleanest certification result is the \emph{un-post-selected} raw $8$-qubit $\llbracket 8,3,2 \rrbracket$ readout ($100\%$ acceptance, zero post-selection), validated across all $32$ syndrome sectors by Theorem~\ref{thm:lp}. We also evaluate the $9$-qubit $Z$-hook flag configuration, in which the flag ancilla interacts with the data prior to the transversal $T/T^\dagger$ and basis-rotation layers and is measured at circuit end alongside the data qubits: under ideal local operations, this deferred ancilla readout commutes with the data basis rotations, consistent with the observed uniform marginal \texttt{flag == 0} acceptance across all four bases---$89.7\%, 89.9\%, 89.6\%, 89.4\%$ on \texttt{ibm\_fez} ($\chi^2 = 0.733$, $\mathrm{df}=3$, $p = 0.865$) and $89.0\%, 88.8\%, 89.3\%, 89.2\%$ on \texttt{ibm\_kingston} ($\chi^2 = 0.444$, $\mathrm{df}=3$, $p = 0.931$)---although marginal acceptance homogeneity alone does not rule out non-local readout crosstalk. Table~\ref{tab:v3_frozen} summarizes the three-context nonlinear win rate $\bar{w}$ (against the exact $32$-sector ceiling $5/6 = 83.33\%$) and strictly out-of-sample four-context LP witnesses (trained on blocks $0$--$1$ and tested on held-out blocks $2$--$3$):
\begin{itemize}
    \item \textbf{Un-post-selected $8$-qubit certification ($100\%$ acceptance):} Under a common-preparation and trusted-Pauli-measurement assumption, raw $8$-qubit $\llbracket 8,3,2 \rrbracket$ certifies magic at $\bar{w} = 87.92 \pm 0.58\%$ ($+15.6\,\mathrm{SE}$ above $5/6$) on \texttt{ibm\_fez} and $87.66 \pm 0.58\%$ ($+14.6\,\mathrm{SE}$) on \texttt{ibm\_kingston}. Evaluating the held-out four-context LP witness against the \emph{expanded $32$-syndrome-sector null polytope} ($827$ unique stabilizer-sector vertices, \texttt{review\_audit/v8\_sector\_verify.py}) confirms positive magic margins of $+0.422 \pm 0.057$ ($+14.6\,\mathrm{SE}$) on \texttt{ibm\_fez} and $+0.532 \pm 0.080$ ($+13.0\,\mathrm{SE}$) on \texttt{ibm\_kingston}.
    \item \textbf{$9$-qubit $Z$-hook flag configuration (\texttt{flag == 0} only):} Prior to flag selection, the larger $9$-qubit circuit ($46$ vs.\ $28\;\mathrm{CZ}$) drops raw win rate by $-2.94\,$pp (\texttt{ibm\_fez}: $84.98\%$) and $-1.22\,$pp (\texttt{ibm\_kingston}: $86.44\%$) relative to raw $8$-qubit readout. Post-selecting on \texttt{flag == 0} ($\sim 89.4\%$ uniform acceptance) lifts the win rate to $88.15 \pm 0.60\%$ ($+15.7\,\mathrm{SE}$; $32$-sector held-out LP margin $+0.526 \pm 0.058$, $+17.9\,\mathrm{SE}$) on \texttt{ibm\_fez} and $89.40 \pm 0.58\%$ ($+20.6\,\mathrm{SE}$; $32$-sector LP $+0.580 \pm 0.059$, $+19.3\,\mathrm{SE}$) on \texttt{ibm\_kingston}. Relative to unflagged $8$-qubit raw readout across the four submission blocks, the exploratory paired block-level difference is statistically consistent with zero on \texttt{ibm\_fez} ($+0.23\,$pp, $95\%$ $t$-CI $[-1.37, +1.84]\,$pp, pooled $z = +0.54$), whereas on \texttt{ibm\_kingston} the $9$-qubit flagged configuration exceeds $8$-qubit raw in all four blocks ($+1.75\,$pp, $95\%$ $t$-CI $[+0.38, +3.11]\,$pp; pooled $z = +4.17$); because the two configurations differ in circuit structure ($46$ vs.\ $28\;\mathrm{CZ}$) and physical qubit layout, we attribute any gain to the tested configuration as a whole rather than isolating the flag alone.
    \item \textbf{Basis-dependent face-check with explicit rejection modeling:} Adding the basis-dependent face check ($Z_{\{0,1,2,3\}}$ etc.\ on mixed bases, $S_X$ on $XXX$) raises descriptive conditional win rates to $90.94\%$ / $90.60\%$ ($8$-qubit) and $90.98\%$ / $92.40\%$ ($9$-qubit). Because each basis filters a different stabilizer, normalizing only accepted shots invalidates the unfiltered $5/6$ bound (conditional null ceilings rise to $\approx 86.5\%$--$86.7\%$ at the observed acceptances); accordingly, we omit $z_{5/6}$ on these two rows and instead evaluate a strictly valid \emph{$36$-observable explicit-rejection LP} (9 outcomes per basis including rejection, $3{,}248$ unique stabilizer-sector vertices, applying the identical face-check filter to both hardware data and all $32$ stabilizer null sectors in \texttt{review\_audit/v8\_sector\_verify.py}). This explicit-rejection test preserves strongly positive held-out magic margins of $+0.452 \pm 0.076$ ($+11.7\,\mathrm{SE}$) / $+0.515 \pm 0.075$ ($+13.5\,\mathrm{SE}$) for $8$-qubit Face-check and $+0.505 \pm 0.080$ ($+12.4\,\mathrm{SE}$) / $+0.561 \pm 0.080$ ($+13.8\,\mathrm{SE}$) for $9$-qubit Flag+Face (the $9$-qubit interpretation additionally requires that \texttt{flag == 0} selects a basis-independent state preparation). Frozen $3$-qubit physical readout ($7\;\mathrm{CZ}$) remains highest at $95.71\%$ and $95.08\%$ ($>60\,\mathrm{SE}$).
\end{itemize}

\begin{table*}[t]
\centering
\caption{Frozen-preparation interleaved single-block campaign (v3, $4\times 1{,}024 = 4{,}096$ shots/context per QPU; verbatim identical transpiled preparation across $\{XXX, XZZ, ZXZ, ZZX\}$). All $\pm$ intervals denote $95\%$ per-shot CIs; $z_{5/6}$ is the separation above the exact $32$-sector ceiling $5/6 = 83.33\%$ (applicable only without basis-dependent filtering). ``Held-out LP'' reports four-context witness margins trained on blocks $0$--$1$ and tested on blocks $2$--$3$ against the expanded $32$-syndrome-sector null polytope: top rows ($^*$) use zero post-selection ($32$ observables, $827$ vertices); middle row uses \texttt{flag == 0} assuming basis-independent flag selection; bottom rows ($^\dagger$) report descriptive conditional win rates alongside $36$-observable \emph{explicit-rejection} LP margins ($9$ outcomes/basis, $3{,}248$ vertices, applying the identical face-check filter to both data and null states; mixed-basis acceptance $90$--$94\%$ / $81$--$83\%$, $XXX$ acceptance $83.3$--$83.7\%$ / $75.9$--$76.0\%$).}
\label{tab:v3_frozen}
\small\setlength{\tabcolsep}{4pt}
\resizebox{\textwidth}{!}{%
\begin{tabular}{@{}lcccccc@{}}
\toprule
Circuit / Criterion ($\mathrm{CZ}$) & \multicolumn{3}{c}{\texttt{ibm\_fez} (\texttt{dc84hatpv6mc73bti0kg})} & \multicolumn{3}{c}{\texttt{ibm\_kingston} (\texttt{dc84hulpv6mc73bti1ig})} \\
\cmidrule(lr){2-4}\cmidrule(lr){5-7}
 & $\bar{w}$ ($95\%$ CI) & $z_{5/6}$ & Held-out LP ($z$) & $\bar{w}$ ($95\%$ CI) & $z_{5/6}$ & Held-out LP ($z$) \\
\midrule
Phys 3q Raw$^*$ ($7$, $100\%$ acc) & $95.71 \pm 0.36\%$ & $+67.8$ & $+0.919 \pm 0.042$ ($+42.9$) & $95.08 \pm 0.38\%$ & $+60.5$ & $+0.916 \pm 0.041$ ($+43.9$) \\
\textbf{$\llbracket 8,3,2 \rrbracket$ 8q Raw$^*$ ($28$, $100\%$ acc)} & $\mathbf{87.92 \pm 0.58\%}$ & $\mathbf{+15.6}$ & $\mathbf{+0.422 \pm 0.057}$ ($\mathbf{+14.6}$) & $\mathbf{87.66 \pm 0.58\%}$ & $\mathbf{+14.6}$ & $\mathbf{+0.532 \pm 0.080}$ ($\mathbf{+13.0}$) \\
\midrule
$\llbracket 8,3,2 \rrbracket$ 9q Flag-only ($46$, $89.7/89.1\%$) & $88.15 \pm 0.60\%$ & $+15.7$ & $+0.526 \pm 0.058$ ($+17.9$) & $89.40 \pm 0.58\%$ & $+20.6$ & $+0.580 \pm 0.059$ ($+19.3$) \\
\midrule
$\llbracket 8,3,2 \rrbracket$ 8q Face-check$^\dagger$ ($83$--$94\%$) & $90.94 \pm 0.53\%$ & --- & $+0.452 \pm 0.076$ ($+11.7$) & $90.60 \pm 0.54\%$ & --- & $+0.515 \pm 0.075$ ($+13.5$) \\
$\llbracket 8,3,2 \rrbracket$ 9q Flag+Face$^\dagger$ ($76$--$83\%$) & $90.98 \pm 0.56\%$ & --- & $+0.505 \pm 0.080$ ($+12.4$) & $92.40 \pm 0.52\%$ & --- & $+0.561 \pm 0.080$ ($+13.8$) \\
\bottomrule
\end{tabular}%
}
\end{table*}

\subsection{Exploratory Campaign (v1), Cross-Day Variability, and $Z$-Hook Flag Results}

\begin{figure*}[t]
  \centering
  \includegraphics[width=0.98\textwidth]{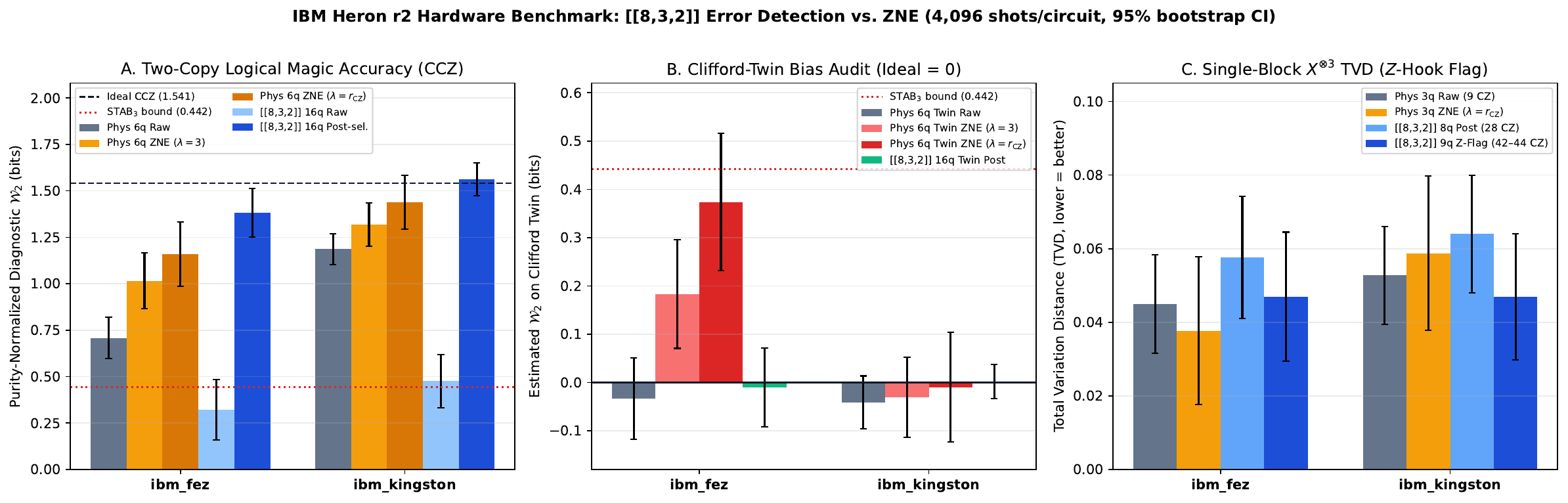}
  \caption{Exploratory single-job campaign v1 on IBM Heron~r2 ($4{,}096$ shots/circuit; $95\%$ bootstrap CI). \textbf{(A)} Two-copy $\mathcal{W}_2$ with the conservative $0.4422$-bit analytic $\mathrm{STAB}_3$ bound and ZNE at $\lambda=3$ and $\lambda=r_{\mathrm{CZ}}$. \textbf{(B)} Clifford-twin bias audit. \textbf{(C)} Single-block $X^{\otimes 3}$ TVD for 3q physical, 8q $\llbracket 8,3,2 \rrbracket$, and 9q $Z$-hook flag.}
  \label{fig:hw}
\end{figure*}

In the exploratory single-job campaign v1 (\texttt{run\_ibm\_832\_ccz.py}, $4{,}096$ shots/circuit, where pre-transpilation folding gave $r_{\mathrm{CZ}} = 2.308$ on \texttt{ibm\_fez} and $2.000$ on \texttt{ibm\_kingston}), post-selected 16-qubit $\llbracket 8,3,2 \rrbracket$ achieved $\mathcal{W}_2 = 1.382 \pm 0.131\,$bits (acc $31.1\%$; $S_X$-only $0.886$, $4\,S_Z$-only $1.137$) on \texttt{ibm\_fez} and $1.562 \pm 0.088\,$bits (acc $40.6\%$; $S_X$-only $1.153$, $4\,S_Z$-only $1.208$) on \texttt{ibm\_kingston}, with smaller point-estimate $|\mathrm{bias}|$ ($0.159$ / $0.021$) than raw physical ($0.708$ / $1.187$) and all nine ZNE variants tested across $\lambda \in \{3, r_{\mathrm{CZ}}, r_{\mathrm{depth}}\}$ (though $95\%$ CIs overlapped at $\lambda = r_{\mathrm{CZ}}$: $z = 1.98$ / $1.42$), while ZNE on the \texttt{ibm\_fez} twin showed $+0.184 \pm 0.113$ ($\lambda=3$) / $+0.374 \pm 0.145$ ($\lambda=r_{\mathrm{CZ}}$) bias (below $0.4330$) and unphysical 3q twin $p(000)=1.0208 > 1$ (Fig.~\ref{fig:hw}). Against the 64-outcome ideal Bell distribution, the v1 post-selected histograms attained $\mathrm{TVD} = 0.096$ (floor $0.058$, $7.3\%$ mass outside ideal support) on \texttt{ibm\_fez} and $0.083$ (floor $0.051$, $5.2\%$ outside support) on \texttt{ibm\_kingston}.

Comparing v1 against v2 (run on consecutive days with different transpiler layouts) provides an empirical measure of layout and day-to-day drift: physical 6-qubit $\mathcal{W}_2$ shifted by $+0.62\,$bits on \texttt{ibm\_fez} ($0.708 \to 1.331$) and $+0.17\,$bits on \texttt{ibm\_kingston} ($1.187 \to 1.360$), whereas post-selected $\llbracket 8,3,2 \rrbracket$ shifted by only $+0.15\,$bits ($1.382 \to 1.534$) and $-0.09\,$bits ($1.562 \to 1.474$), demonstrating substantially higher stability across calibrations. Finally, in the single-block $X^{\otimes 3}$ v1 test (Table~\ref{tab:hw_single}, Fig.~\ref{fig:hw}C), adding the 9-qubit $Z$-hook flag reduced post-selected TVD on both chips ($0.0576 \to 0.0470$ on \texttt{ibm\_fez}, $z=-0.90$; $0.0640 \to 0.0469$ on \texttt{ibm\_kingston}, $z=-1.52$), though differences relative to 3-qubit raw ($0.0449$ / $0.0527$) and ZNE ($0.0377$ / $0.0588$) lie within $95\%$ shot-noise CIs ($z = +0.18$ / $-0.56$).

\begin{table}[t]
\centering
\caption{Exploratory v1 single-block $X^{\otimes 3}$ TVD ($\pm 95\%$ bootstrap CI; ideal shot-noise floor $0.0135$--$0.0167$).}
\label{tab:hw_single}
\footnotesize\setlength{\tabcolsep}{4pt}
\resizebox{\columnwidth}{!}{%
\begin{tabular}{@{}lcc@{}}
\toprule
Protocol ($\mathrm{CZ}$) & \texttt{ibm\_fez} & \texttt{ibm\_kingston} \\
\midrule
Phys 3q Raw ($9$) & $0.0449 \pm 0.0135$ & $0.0527 \pm 0.0130$ \\
Phys 3q ZNE, $\lambda=r_{\mathrm{CZ}}$ ($9/21$) & $0.0377 \pm 0.0209^\dagger$ & $0.0588 \pm 0.0213$ \\
$\llbracket 8,3,2 \rrbracket$ 8q Post (28; 80/83\%) & $0.0576 \pm 0.0160$ & $0.0640 \pm 0.0153$ \\
$\llbracket 8,3,2 \rrbracket$ 9q Flag Post (42--44; 68/71\%) & $0.0470 \pm 0.0169$ & $0.0469 \pm 0.0160$ \\
\bottomrule
\end{tabular}%
}
\par\smallskip\raggedright\footnotesize $^\dagger$3q twin ZNE overshoots to unphysical $p(000)=1.0208$ ($\lambda=3$) / $1.0518$ ($\lambda=r_{\mathrm{CZ}}$).
\end{table}

\subsection{Cross-Platform Validation on All-to-All Trapped-Ion Hardware (\texttt{IonQ Forte Enterprise})}

To evaluate the identical unflagged 16-qubit $\llbracket 8,3,2 \rrbracket$ two-copy Bell-magic protocol on an all-to-all trapped-ion architecture free of $\mathrm{SWAP}$-routing overhead---noting that changing platform alters hardware architecture, native gates, and noise physics simultaneously rather than isolating routing alone---we executed the $32$-$\mathrm{CNOT}$ $\mathrm{CCZ}$ circuit (\texttt{bell16\_832\_ccz\_ionq.qasm}, $300$ shots, job \texttt{dd219835-\allowbreak a6cf-\allowbreak 4257-\allowbreak 8378-\allowbreak a4adcf3a8ebe}) and its Clifford twin ($T/T^\dagger \to S/S^\dagger$, \texttt{bell16\_832\_twin\_ionq.qasm}, $200$ shots, job \texttt{da7d6f66-\allowbreak d872-\allowbreak 40b2-\allowbreak 9d20-\allowbreak f8b5cfec6b2f}) on the 36-qubit processor \texttt{IonQ Forte Enterprise} (\texttt{ionq:forte-ent} via Open Quantum; calibration 1Q fidelity $99.98\%$, 2Q fidelity $98.63\%$, $T_1=188\,$s, $T_2=950\,$ms).

Across the studied executions, removing the $93$--$104$ $\mathrm{SWAP}$-routing two-qubit gates accompanies a jump in joint syndrome acceptance ($S_X \cap 4\,S_Z$) from $41.2\%$--$41.5\%$ ($\mathrm{CCZ}$) and $33.0\%$--$37.0\%$ (Clifford twin, where barrier-prevented cancellations increased IBM's twin count to $128$--$147\;\mathrm{CZ}$) on IBM Heron~r2 to $63.33\%$ ($190/300$; $S_X$ $73.00\%$, $4\,S_Z$ $74.33\%$) for $\mathrm{CCZ}$ and a symmetric $62.50\%$ ($125/200$; $S_X$ $74.00\%$, $4\,S_Z$ $73.50\%$) for the $32$-$\mathrm{CNOT}$ Clifford twin---closely matching the zero-error survival estimate $0.9863^{32} \approx 64.3\%$. Post-selection raises the empirical swap-test expectation $\hat{\gamma}$ (corresponding to logical purity $\mathrm{Tr}(\rho_L^2)$ under factorized identical copies) from $0.720$ to $0.979 \pm 0.029$ ($95\%$ CI; $\mathrm{SE}=0.015$) on $\mathrm{CCZ}$---significantly above \texttt{ibm\_fez} ($0.938 \pm 0.010$, $z=+2.60$) and \texttt{ibm\_kingston} ($0.912 \pm 0.011$, $z=+4.21$)---and from $0.820$ to $0.968 \pm 0.044$ on the Clifford twin, while reducing probability mass outside the ideal 29-outcome (8-outcome twin) Bell support to just $1.58\%$ ($3/190$) and $1.60\%$ ($2/125$), $2.5$--$6.0\times$ lower than IBM Heron~r2 ($3.97\%$--$5.22\%$ $\mathrm{CCZ}$; $8.67\%$--$9.57\%$ twin).

\begin{figure*}[t]
  \centering
  \includegraphics[width=0.98\textwidth]{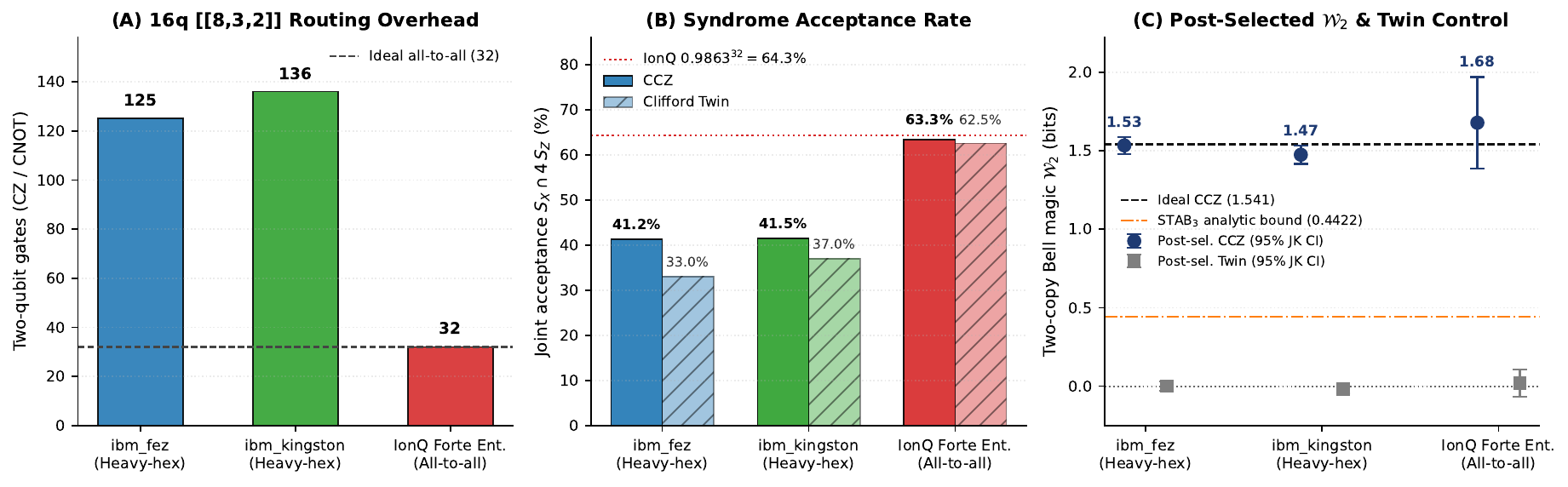}
  \caption{Cross-platform 16-qubit $\llbracket 8,3,2 \rrbracket$ Bell-magic benchmark across heavy-hex superconducting (\texttt{ibm\_fez}, \texttt{ibm\_kingston}; pooled $12{,}288$ shots/circuit) and all-to-all trapped-ion (\texttt{IonQ Forte Enterprise}; $300$ $\mathrm{CCZ}$ / $200$ twin shots) processors. \textbf{(A)} Two-qubit gate count ($125$--$136\;\mathrm{CZ}$ vs.\ ideal $32\;\mathrm{CNOT}$). \textbf{(B)} Joint syndrome acceptance $S_X \cap 4\,S_Z$ for $\mathrm{CCZ}$ ($41.2\%$--$41.5\%$ vs.\ $63.3\%$, matching $0.9863^{32}=64.3\%$) and Clifford twin ($33.0\%$--$37.0\%$ vs.\ $62.5\%$). \textbf{(C)} Post-selected $\mathcal{W}_2$ ($\pm 95\%$ delete-1 jackknife CI) for $\mathrm{CCZ}$ and Clifford-twin controls relative to ideal ($1.541$) and the conservative $0.4422$-bit analytic $\mathrm{STAB}_3$ bound.}
  \label{fig:cross_platform}
\end{figure*}

Because naive bootstrap resampling with replacement at small $N_{\mathrm{ps}}$ ($190$/$125$) introduces duplicate draws of identical original shots into the collision U-statistic $\hat{C}_2$ (biasing bootstrap replicates of $\mathcal{W}_2$ downward by $-0.176\,$bits on $\mathrm{CCZ}$), we evaluate exact delete-1 jackknife uncertainties across all three QPUs (jackknife bias $+0.007\,$bits on IonQ $\mathrm{CCZ}$, $-0.001\,$bits on twin; on high-shot IBM v2, jackknife and bootstrap SEs agree within $0.0003\,$bits). Using the unbiased $U$-statistic estimator (plug-in $\hat{\gamma}^2$ agrees within $<0.001\,$bits), post-selected IonQ $\mathrm{CCZ}$ yields diagnostic $\mathcal{W}_2 = 1.678 \pm 0.291\,$bits ($95\%$ jackknife CI $[1.387, 1.969]$, $\mathrm{SE}=0.148$, matching the ideal $N_{\mathrm{ps}}=190$ Monte Carlo sampling $\mathrm{SD}=0.154$; raw $1.338 \pm 0.276\,$bits), fully consistent with the ideal $1.5406\,$bits ($+0.93\,\mathrm{SE}$, ideal one-sided sampling $p=0.224$) and $+8.33\,\mathrm{SE}$ above the $0.4422$-bit Lemma~\ref{lem:w2bound} threshold (conditional on post-selected logical factorization $\rho_L\otimes\sigma_L$, since syndrome-equality filtering can couple independent physical stabilizer mixtures as shown in Sec.~2.2). The Clifford twin gives $\mathcal{W}_2 = +0.021 \pm 0.087\,$bits ($95\%$ CI $[-0.066, +0.109]$, $\mathrm{SE}=0.045$; raw $+0.024 \pm 0.216\,$bits), statistically compatible with zero (no detectable false-positive magic) and yielding a direct $\mathrm{CCZ}$-minus-twin separation of $\Delta\mathcal{W}_2 = +1.657 \pm 0.304\,$bits ($\mathrm{SE}=0.155$, $+10.69\,\mathrm{SE}$) from $500$ total shots (Fig.~\ref{fig:cross_platform}, Table~\ref{tab:cross_platform}).

\begin{table*}[t]
\centering
\caption{Cross-platform 16-qubit $\llbracket 8,3,2 \rrbracket$ Bell-magic comparison across heavy-hex superconducting (IBM Heron~r2, pooled $12{,}288$ raw shots/circuit) and all-to-all trapped-ion (\texttt{IonQ Forte Enterprise}, $300$ $\mathrm{CCZ}$ / $200$ twin shots) processors. All $\pm$ intervals denote $95\%$ delete-1 jackknife CIs ($1.96\,\mathrm{SE}$); $\hat{\gamma}$ is the post-selected swap-test expectation (logical purity under $\rho\otimes\rho$), and ``Support leakage'' is the post-selected probability mass outside the ideal 29-outcome $\mathrm{CCZ}$ Bell support (distinct from physical non-computational $\lvert 2\rangle$-state leakage).}
\label{tab:cross_platform}
\small\setlength{\tabcolsep}{4pt}
\resizebox{\textwidth}{!}{%
\begin{tabular}{@{}lccccccc@{}}
\toprule
Processor & Topology & 2Q (CCZ/Tw) & Accept (CCZ/Tw) & PS Swap $\hat{\gamma}$ & Support leakage & PS $\mathcal{W}_2$ CCZ (bits) & PS $\mathcal{W}_2$ Twin (bits) \\
\midrule
\texttt{ibm\_fez} & Heavy-hex & $125/128\;\mathrm{CZ}$ & $41.2\% / 33.0\%$ & $0.938 \pm 0.010$ & $3.97\%$ & $1.534 \pm 0.055$ & $+0.001 \pm 0.031$ \\
\texttt{ibm\_kingston} & Heavy-hex & $136/147\;\mathrm{CZ}$ & $41.5\% / 37.0\%$ & $0.912 \pm 0.011$ & $5.22\%$ & $1.474 \pm 0.058$ & $-0.017 \pm 0.028$ \\
\textbf{\texttt{IonQ Forte Ent.}} & \textbf{All-to-all} & $\mathbf{32/32\;\mathrm{CNOT}}$ & $\mathbf{63.3\% / 62.5\%}$ & $\mathbf{0.979 \pm 0.029}$ & $\mathbf{1.58\%}$ & $\mathbf{1.678 \pm 0.291}$ & $\mathbf{+0.021 \pm 0.087}$ \\
\bottomrule
\end{tabular}%
}
\end{table*}

\section{Discussion and Limitations}

Across twelve hardware jobs on heavy-hex superconducting and all-to-all trapped-ion processors, our study establishes when single-block and Bell-basis readouts certify logical magic (Theorem~\ref{thm:lp}, Proposition~\ref{prop:counterexample}, Lemma~\ref{lem:w2bound}), demonstrates un-post-selected frozen-preparation single-block certification valid across all $32$ syndrome sectors (campaign v3), and quantifies how sensitive QED-vs-ZNE comparisons are to noise-scaling assumptions and resource definitions. On IBM Heron~r2, post-selected $\llbracket 8,3,2 \rrbracket$ outperforms gate-folded ZNE at $\lambda=3$ without readout mitigation on \texttt{ibm\_fez} ($z=+2.68$), exhibits lower Clifford-twin bias and $2$--$4\times$ smaller cross-day drift than unencoded circuits, and uses half the shot count (at $1.04$--$1.31\times$ cumulative $\mathrm{CZ}$ executions), whereas a calibration-based sensitivity analysis ($\lambda_{\mathrm{eff}}\approx 1.88$) closes the \texttt{ibm\_fez} gap and brings ZNE's point estimate closer to ideal on \texttt{ibm\_kingston}.

Four concrete limitations define the next steps:
\begin{enumerate}
    \item \textbf{Readout-mitigated ZNE, spacetime overhead, and formal equivalence testing.} Because readout contributes $\sim 56\%$ of the 6-qubit error budget and is unscaled by gate folding, pairing ZNE with readout mitigation (e.g., TREX or M3) and comparing against $\llbracket 8,3,2 \rrbracket$ under pre-specified equivalence margins---accounting jointly for spatial qubit overhead ($16$ vs.\ $6$ physical qubits for two-copy Bell sampling; $8$--$9$ vs.\ $3$ for single-block), post-selection variance scaling ($1/p_{\mathrm{accept}}$), qubit-depth-shot spacetime volume ($1.61\times$--$2.18\times$), and cumulative 2Q-gate budgets---is the cleanest test of whether ZNE closes the remaining gap without increasing twin bias.
    \item \textbf{Multi-layout and multi-day sampling.} Our three v2 repeats per chip were submitted back-to-back on one layout and calibration, capturing shot noise rather than spatial/temporal drift (which is instead bounded by the v1$\to$v2 shifts). Future benchmarks should randomize physical layouts across multiple days and archive the full transpiled ISA circuits.
    \item \textbf{Encoded-vs-physical gap in single-block readout and post-selection Bell factorization.} While our frozen-preparation interleaved v3 campaign provides our primary un-post-selected $8$-qubit magic certification across all $32$ syndrome sectors ($+14.6$ to $+15.6\,\mathrm{SE}$ above $5/6$; expanded $32$-sector LP witnesses $+13.0$ to $+14.6\,\mathrm{SE}$; explicit-rejection $36$-observable face-check witnesses $+11.7$ to $+13.8\,\mathrm{SE}$) and shows a paired block-level gain for the $9$-qubit flagged configuration on \texttt{ibm\_kingston} ($+1.75\,$pp, $95\%$ $t$-CI $[+0.38, +3.11]$) alongside a null paired difference on \texttt{ibm\_fez} ($+0.23\,$pp, $95\%$ $t$-CI $[-1.37, +1.84]$), unencoded $3$-qubit physical readout ($95.7\%$ / $95.1\%$) still outperforms the $8$- and $9$-qubit encoded blocks on heavy-hex hardware due to the $4$--$6.6\times$ $\mathrm{CZ}$ routing overhead. Conversely, two-copy post-selected Bell $\mathcal{W}_2$ acts as a diagnostic conditional on \emph{post-selected logical factorization} $\rho_L\otimes\sigma_L$ (Proposition~\ref{prop:counterexample}, Lemma~\ref{lem:w2bound}, and the syndrome-equality coupling counterexamples of Sec.~2.2), because matching-syndrome filtering can correlate initially independent physical stabilizer blocks.
    \item \textbf{Static $d_Z = 2$ preparation, higher-shot trapped-ion ZNE, and scaling beyond $d_Z = 2$.} Because $\llbracket 8,3,2 \rrbracket$ is a distance-$2$ error-detecting code, our experiments benchmark static transversal state preparation and immediate destructive readout rather than multi-round dynamical fault-tolerant computation. Moreover, while our \texttt{IonQ Forte Enterprise} executions isolate the all-to-all connectivity advantage ($32\;\mathrm{CNOT}$s, $63.3\%$ acceptance, $\hat{\gamma}=0.979$, $1.58\%$ support leakage), their $300$/$200$-shot budget leaves a larger statistical uncertainty ($\mathrm{SE}=0.148\,$bits, $95\%$ CI $\pm 0.291$) than our $12{,}288$-shot IBM runs, and direct ZNE-vs-ED comparisons apply strictly to heavy-hex IBM hardware. Running matched high-shot ZNE vs.\ $\llbracket 8,3,2 \rrbracket$ head-to-head on trapped ions and extending the benchmark to distance-3 color-code switching~\cite{daguerre2025codeswitching} and magic-state cultivation~\cite{rosenfeld2026cultivation} are immediate next steps.
\end{enumerate}

\section*{Acknowledgments}
We acknowledge the use of IBM Quantum services (IBM Quantum Open Plan) and Open Quantum (free Spark credits on IonQ Forte Enterprise) for this work. The views expressed are those of the authors and do not reflect the official policy or position of IBM, IonQ, or Open Quantum. During manuscript preparation, generative AI assistants (Google Gemini / Antigravity and OpenAI ChatGPT) were used for English language editing, LaTeX formatting, plotting/audit script refactoring, and independent adversarial verification checks; all theoretical proofs, hardware executions, statistical analyses, and final manuscript claims were independently verified by the authors, who take full responsibility for the content.

\section*{Statements and Declarations}
\noindent\textbf{Funding.} The authors received no specific financial funding for this work.

\noindent\textbf{Competing interests.} The authors declare no competing interests.

\noindent\textbf{Author contributions.} F.M.V.: Conceptualization, Methodology, Software, Investigation, Formal analysis, Visualization, Writing -- original draft, Writing -- review \& editing. V.G.S.\ and A.O.N.T.: Validation, Formal analysis, Writing -- review \& editing.

\noindent\textbf{Ethics approval and consent.} Not applicable (this study involves no human participants or animal subjects).

\noindent\textbf{Data and code availability.} All simulation, hardware-execution, plotting, and analysis scripts (\texttt{day1\_validation.py}, \texttt{bell\_16q\_magic.py}, \texttt{qiskit\_circuits.py}, \texttt{run\_ibm\_832\_ccz.py}, \texttt{run\_ibm\_832\_v2\_fixed\_layout.py}, \texttt{run\_ibm\_v3\_single\_block\_certified.py}, \texttt{plot\_benchmarks.py}, \texttt{plot\_ibm\_hardware\_results.py}, \texttt{analyze\_v2\_fixed\_layout.py}, \texttt{plot\_cross\_platform\_ibm\_vs\_ionq.py}, plus the historical exploratory script \texttt{analyze\_v3\_single\_block.py} superseded by \texttt{review\_audit/v8\_sector\_verify.py}), independent audit scripts covering all $32$ syndrome sectors, rational LP certificates, explicit-rejection $36$-observable witnesses, v2 ZNE-vs-QED bootstrap intervals, and Proposition~\ref{prop:counterexample}/Lemma~\ref{lem:w2bound} verification (\texttt{review\_audit/}), exported OpenQASM circuits (\texttt{circuits\_export/}, \texttt{openquantum\_qasm\_16q/}), and raw hardware count JSONs with saved calibration/layout/QASM3 metadata for all twelve hardware jobs---ten on IBM Heron~r2 (v1: \texttt{dc658i2nj2vs73dmafu0}, \texttt{dc659rts2omc738hi0hg}; v2: \texttt{dc6q3d2nj2vs73dn7kg0}, \texttt{dc6q3dinj2vs73dn7kh0}, \texttt{dc6q3dthdvas73bss8ag}, \texttt{dc6q3dqnj2vs73dn7ki0}, \texttt{dc6q3edhdvas73bss8cg}, \texttt{dc6q3emq4uuc73ac0ohg}; v3: \texttt{dc84hatpv6mc73bti0kg}, \texttt{dc84hulpv6mc73bti1ig}) and two on \texttt{IonQ Forte Enterprise} (\texttt{dd219835-\allowbreak a6cf-\allowbreak 4257-\allowbreak 8378-\allowbreak a4adcf3a8ebe}, \texttt{da7d6f66-\allowbreak d872-\allowbreak 40b2-\allowbreak 9d20-\allowbreak f8b5cfec6b2f})---are archived in the accompanying runnable reproducibility bundle (\href{https://doi.org/10.6084/m9.figshare.35230609}{DOI:~10.6084/m9.figshare.35230609}; arXiv source bundle available at \texttt{arXiv:2612.04259}).


\begin{thebibliography}{19}
\bibitem{bravyi2005universal} S. Bravyi and A. Kitaev, ``Universal quantum computation with ideal Clifford gates and noisy ancillas,'' \emph{Physical Review A} \textbf{71}, 022316 (2005).
\bibitem{leone2022stabilizer} L. Leone, S. F. E. Oliviero, and A. Hamma, ``Stabilizer R\'enyi entropy,'' \emph{Physical Review Letters} \textbf{128}, 050402 (2022).
\bibitem{bluvstein2024logical} D. Bluvstein, S. J. Evered, A. A. Geim, S. H. Li, H. Zhou, T. Manovitz, S. Ebadi, M. Cain, M. Kalinowski, D. Hangleiter, \emph{et al.}, ``Logical quantum processor based on reconfigurable atom arrays,'' \emph{Nature} \textbf{626}, 58--65 (2024).
\bibitem{honciuc2024implementing} D. Honciuc Menendez, A. Ray, and M. Vasmer, ``Implementing fault-tolerant non-Clifford gates using the $\llbracket 8,3,2 \rrbracket$ color code,'' \emph{Physical Review A} \textbf{109}, 062438 (2024).
\bibitem{wang2024fault} Y. Wang, S. Simsek, T. M. Gatterman, \emph{et al.}, ``Fault-tolerant one-bit addition with the smallest interesting colour code,'' \emph{Science Advances} \textbf{10}, eado9024 (2024).
\bibitem{gupta2024encoding} R. S. Gupta, N. Sundaresan, T. Alexander, \emph{et al.}, ``Encoding a magic state with beyond break-even fidelity,'' \emph{Nature} \textbf{625}, 259--263 (2024).
\bibitem{daguerre2025codeswitching} L. Daguerre, R. Blume-Kohout, N. C. Brown, D. Hayes, and I. H. Kim, ``Experimental demonstration of high-fidelity logical magic states from code switching,'' \emph{Physical Review X} \textbf{15}, 041008 (2025).
\bibitem{gidney2024cultivation} C. Gidney, N. Shutty, and C. Jones, ``Magic state cultivation: growing T states as cheap as CNOT gates,'' arXiv:2409.17595 [quant-ph] (2024).
\bibitem{rosenfeld2026cultivation} E. Rosenfeld, C. Gidney, D. Roberts, A. Morvan, N. Lacroix, D. Kafri, \emph{et al.}, ``Magic state cultivation on a superconducting quantum processor,'' \emph{Science} \textbf{394}(6827), 1007--1012 (2026), DOI: 10.1126/science.aee7961 [arXiv:2512.13908 [quant-ph]].
\bibitem{garner2026colorcode} S. Garner, A. Hoyt, S. Kan, \emph{et al.}, ``Early Fault-Tolerant Magic State Synthesis and Spacetime Efficient Analog Rotations with Color Code on a Superconducting Quantum Processor,'' arXiv:2611.00404 [quant-ph] (2026).
\bibitem{kumar2026contextuality} S. Kumar, E. Rosenberg, A. Grajales Dau, R. Cortinas, \emph{et al.}, ``Quantum--classical separation in bounded-resource tasks arising from measurement contextuality,'' \emph{Science} \textbf{394}(6826), 870--874 (2026), DOI: 10.1126/science.aec3042 [arXiv:2512.02284 [quant-ph]].
\bibitem{vono2026hardware} F. M. Vono, V. G. Santos, and A. O. N. de Toledo, ``Benchmarking Flat Non-Clifford Hypergraph States, Antipodal Obstructions, and Contextuality Games on IBM Heron~r2 and Trapped-Ion Processors,'' arXiv:2611.34683v2 [quant-ph] (2026).
\bibitem{campbell2016smallest} E. T. Campbell, ``The smallest interesting colour code,'' \url{https://earltcampbell.com/2016/09/26/the-smallest-interesting-colour-code/} (2016) (Accessed Nov. 2026).
\bibitem{kubica2015unfolding} A. Kubica, B. Yoshida, and F. Pastawski, ``Unfolding the color code,'' \emph{New Journal of Physics} \textbf{17}, 083026 (2015).
\bibitem{vasmer2019three} M. Vasmer and D. E. Browne, ``Three-dimensional surface codes: Transversal gates and fault-tolerant architectures,'' \emph{Physical Review A} \textbf{100}, 012312 (2019).
\bibitem{temme2017error} K. Temme, S. Bravyi, and J. M. Gambetta, ``Error mitigation for short-depth quantum circuits,'' \emph{Physical Review Letters} \textbf{119}, 180509 (2017).
\bibitem{li2017efficient} Y. Li and S. C. Benjamin, ``Efficient variational quantum simulator incorporating active error minimization,'' \emph{Physical Review X} \textbf{7}, 021050 (2017).
\bibitem{czarnik2021error} P. Czarnik, A. Arrasmith, P. J. Coles, and L. Cincio, ``Error mitigation with Clifford quantum-circuit data,'' \emph{Quantum} \textbf{5}, 592 (2021).
\bibitem{haug2023scalable} T. Haug and M. S. Kim, ``Scalable measures of magic resource for quantum computers,'' \emph{PRX Quantum} \textbf{4}, 010301 (2023).
\end{thebibliography}
\end{document}